%% file: paper.tex
\documentclass[conference]{IEEEtran}
\usepackage[T1]{fontenc}\usepackage{newtxtext,newtxmath}
\usepackage{eso-pic}\AddToShipoutPictureBG*{\AtPageUpperLeft{\raisebox{-0.45in}{\makebox[\paperwidth]{\parbox{0.8\paperwidth}{\centering\footnotesize This work has been submitted to the IEEE for possible publication. Copyright may be transferred without notice, after which this version may no longer be accessible.}}}}}
\usepackage{tabularx,url,tikz,xcolor}
\usepackage[hidelinks]{hyperref}
\usetikzlibrary{shapes.geometric}

\AtBeginDocument{\ifdefined\hypersetup\hypersetup{pdftitle={Governance Without Authorship: Answering for Agent-Built Systems}, pdfauthor={Holden McCullough-Richard}, pdfkeywords={agentic software engineering, agentic velocity, governance conversion, conceptual replication}}\fi} %
\input{figstyle}
\IEEEoverridecommandlockouts
\begin{document}
\widowpenalty=10000\clubpenalty=10000\hyphenpenalty=10000\exhyphenpenalty=10000\emergencystretch=3em %
\title{Governance Without Authorship:\\ Answering for Agent-Built Systems}
\author{\IEEEauthorblockN{Holden McCullough-Richard}\IEEEauthorblockA{University of Vermont\\hgrichar@uvm.edu}\thanks{The author did not seek ethics review because he was studying his own development process. As the sole participant, he chose to record and study his work without a separate consent process.}}
\maketitle
\begin{abstract}Delegating implementation comes with the burden of verification. In “Cheap Code, Costly Judgment: A Case Study on Governable Agentic Software Engineering,” Davis et al. traced how an experienced engineer turned failures into controls that constrained later agent work. How does that process work when the developer also relies on agents to judge the code they produce? This independent conceptual replication follows a developer with no prior Swift or iOS experience who used coding agents to build Kabu, an iOS app. Using 171 session logs and a ledger of 628 defects and near-misses, the study traced selected failures to the controls they prompted and examined whether those controls caught a recurrence. In the research ledger, one entry’s date disagreed with the session it cited. The check added after that failure caught another mismatch the following day, before commit. Four of the seven registered measures missed their expectations. Across the record, agents proposed rules, and the developer decided which to adopt. The developer could challenge their conclusions and govern which work went ahead while still relying on agents for much of the technical judgment behind those decisions. This suggests that a developer who cannot judge the code can still govern it by deciding and enforcing what must be checked, which this paper calls governance without authorship.\end{abstract}
\section{Introduction}
A developer who delegates implementation to a coding agent still has to answer for the system it produces [1]. The central difficulty comes when the developer cannot comprehensively review the code. Security defects can persist in agent-built applications [2], and a record of who approved a change says little about what that person verified [3]. What can the developer rely on when deciding whether the work should proceed?

Davis et al. studied how an experienced engineer made that decision as failures recurred. Fig. 1 shows their five-step loop from failure through classification, conversion, and constraint to compounding [1]. The engineer interpreted failures and changed the environment so that later work encountered the controls he had built. As examples accumulated, the agent also began suggesting interventions [1, Sec. VII-E]. The original study leaves open whether developers with less expertise could achieve comparable outcomes [1, Sec. VIII-C]. That raises the question of who supplies the technical judgment when the developer needs help recognizing the failure itself.

\input{fig-1-loop}
This paper examines that question through a conceptual replication [4] following a computer science undergraduate with no prior Swift or iOS experience who used coding agents to build Kabu, an iOS app. His session logs and defect ledger make it possible to follow a failure beyond its initial repair and see whether the resulting check caught the same kind of error later. They also record occasions when he let the agent continue, challenged its conclusions, or asked for further verification. This paper calls the responsibility he retained for deciding what work could proceed, and what evidence he could vouch for, governance without authorship. The study makes two contributions.

\begin{itemize}
\item \textbf{Conceptual replication.} This study shows how a developer without prior Swift experience could build governance that caught recurring failures and constrained later agent work.
\item \textbf{Governance without authorship.} This study traces how the subject’s role changed as implementation and verification were delegated to agents. The subject could challenge an agent’s conclusion and require it to finish the planned work. He could also check the evidence he submitted to App Review, though the acceptance decision remained with the platform.
\end{itemize}
\section{Background and related work}
\subsection{The original process and the comparison this case makes}
The original study [1, Sec. III-B] looks at “the process through which an engineer delegated work to agents, interpreted their outputs, and adapted the development environment over time.” Velocity is defined in the original study as the “rate at which agents generate, modify, repair, test, and document software under human direction” [1, Fig. 4b]. This case also considers agent output relative to the subject’s capacity to judge it. This is a qualitative interpretation of output and recorded review practices, not a rate inferred from observed failures.

Governance conversion responds to a failure class with a durable change to the architecture or controls governing later work [1, Fig. 4a]. These controls may guide agents through nondeterministic instructions or constrain their actions through deterministic checks. A local repair fixes a specific instance of failure without necessarily changing how later development may encounter the same failure. Structural conversion addresses the foundational failure class by changing the environment or controls, which later work inherits. This study’s counting condition, C1, is defined in Section III-B.

Persistent conversion is expected to compound when later work benefits from the controls previously established, though the original authors found compounding “a tendency, not strict monotonicity” [1, Sec. VI-C]. An adaptive governing structure does not ensure removal of the failure class.

\subsection{The closest work and remaining question}
Fawzy et al.’s survey of 162 participants reports experience-related differences in verification practices, which the authors interpret as a potential perception–action gap [5]. Huang et al. observed that experienced developers control agents through their own planning and their validation of agent output rather than simply delegating the work [6]. Deng et al. audited 200 deployed applications and found persistent security risks. In a separate replay of 70 vulnerabilities, a hardened harness reduced how often the vulnerabilities recurred [2]. A neighboring study whose subject was also a non-expert [7] recorded multiple agent-built checks failing on multiple occasions, suggesting that human oversight is still an influential factor.

MAGE (Model-Based Agentic Software Engineering) [8] argues that as AI code generation increases implementation capacity, engineering judgment becomes relatively scarce. MAGE’s core claim is that “durable engineering progress from agentic work depends not only on agentic capacity, but also on the quality of the engineering environment in which agents operate” [8, Sec. 5].

\subsection{App Review}
Creating an iOS app means answering to the platform’s gatekeeper, in this case, Apple App Review. An iOS application only reaches the App Store through App Review, which checks applications against Apple’s App Review guidelines [9]. Kabu answered to two kinds of requirement. The published guidelines set what the app must meet (e.g., 4.3(a) on spam, 5.1.1 on data collection), while the developer’s declarations state what the app claims about itself, which the attestation register tracked.

\section{Method}
\subsection{Questions and design}
RQ1: “Through what process can high-velocity agentic implementation be converted into governable progress?” [1, Sec. III-A]

RQ2: How did the division of judgment and authority between the developer and agents change across conversion steps during the logged period, and how far did conversion reach for platform rulings and failures in responding to them?

This study examines the questions through a first-person case study [10]. Under the SIGSOFT standard [4], this study is a conceptual, extended, and external replication. It keeps the original research question, but changes the record, the unit of analysis, and the context, adds RQ2, and was conducted outside the original team. The case in question is the subject’s process across all agent-built work throughout the case window of 30 weeks and a logged case-study window over 14 weeks (see Table I).

This paper approaches the conceptual replication of the original study from the non-expert software engineering perspective [1, Sec. VIII-C], as the original Subject “has sixteen years of professional experience” [1, Sec. III-D], while this case’s subject is a fourth-year undergraduate university student. When the subject adopted the replication framing, he expected the failure-to-control loop to hold. Given his lack of Swift experience, he expected to rely more heavily on agents to recognize failures, verify fixes, and propose controls. What was unknown was whether the loop holds when the developer cannot judge the code, and who supplies the judgment at step 2. The original paper studies a solo expert subject who records contemporaneous notes which have been interpreted retrospectively by the co-authoring team along with the Subject [1, Secs. III-B, VIII-B]. Here, the subject was the sole human interpreter, while agents drafted logs, ledger rows, and data summaries that he approved, corrected, and interpreted.

\input{tab-a04-study-comparison}
\subsection{Evidence and units}
The record has five sources. The session logs number 171, 156 of them under the revised v2 regime from August 2. The ledger holds 628 rows, one per defect or near-miss, with 18 columns and controlled vocabularies, and a Python script checks the integrity of each written row before every commit and push. The attestation register held seven promises when the paper’s numbers were frozen on October 16, along with the gatekeeper log (13 rows: 9 events, 4 corrections or additions). The agent’s transcripts are kept private and used for aggregate counts in the registered analysis (P4g) and for private-source checks. Lastly, the subject’s own dictated notes are kept verbatim.

This study anchors the ledger rows as the unit of analysis (the original study’s unit of analysis is a recorded incident built into an analytic memo [1, Secs. III-C, V-A]). This offers a selection-by-rule process, compared to the original study’s practiced selection by salience. Here, a failure is any defect or near-miss that earns a ledger row, meaning it changed, or if merged would have changed, how a system runs, what it stores, how secure or compliant it is, or what its users see. A failure class is a kind of failure that can recur, which governance conversion answers with a durable change in how future work is governed. A row is written in the ledger, in most cases (490 of 628), during the same turn the failure is caught. A row can link to the session during which it was found, the declared promise (the attestation surface) it touched, and the platform event that exposed it.

\input{fig-2-kabu}
For the traced cases, this study counts a conversion once a control catches a later instance of the same failure class (condition C1). C1 applies to the governance conversion step in the original study’s loop [1, Fig. 4a]. Section V also reports how many ledger rows recorded a rule or gate as the remedy. Those counts alone do not show whether the control caught a recurrence.

Session logging began with the research regime. For the first 16 weeks, the available evidence comes from Git, the private claude.ai archive, and Claude Code transcripts. There are at least 14 known unlogged sessions never reconstructed. Seventeen ledger rows were written in later sessions, reconstructed from agent memory and documents, recording failures from before the research regime. These rows are marked “retro” and synthesized separately from live rows, since back-filled rows favor defects that were remembered or documented.

Reach is measured on a ranked scale: none, local patch, standing human control, machine gate. A level records what kind of control the case produced, not whether it works. Whether it works is shown only when C1 is met.

\subsection{Analysis and researcher roles}
Similarly to the original study [1, Sec. III-C], most of this case analysis and record examination take place after the fact. Unlike the original study, this study also wrote down and dated the expected results of seven measures before computing them, with disclosed exceptions (Table II). A registration is defined as an entry in the study’s README, which defines the measure, its population, and the expected result before the measure is computed. The registered measures are labeled P4a through P4i, while labels like P1 or P3 refer to the regime’s standing rules. P4a was registered for the subject to code first. The agent coded first instead, and its results were sealed. Before seeing them, the subject classified 48 of the 68 rows as local on the blind pass and 53 after checking sources.

P4e, P4f, and P4g attempt to mirror MAGE’s churn, model maintenance, and reconstruction cost measures, respectively [8, Sec. 7.2]; P4h and P4i work to mirror the measures that the original authors propose [1, Sec. VI-C] for the original study’s own propositions.

The developer in the case is referred to as the subject: a computer science undergraduate (BS) at a U.S. university, beginning a master’s in complex systems and data science, who is also the examiner of his own case study. The case covers all of his work under the regime, with examples identified as Kabu or research-record work where results are used. Outside input came from a course instructor’s mentorship and from Professor Davis’s recommendation to frame the study as a replication, adopted on September 29, after logging had begun and before the numbers freeze.

Agents draft the rules and rows, while approval remains with the subject. The subject reviews, edits, and approves them case by case, a show-before-write procedure, with recorded exceptions where drafts were written without prior subject approval or approval became a standing veto (often during long-horizon tasks). The subject specifically notes that he only skims through long drafts, rarely edits, and trusts the governance architecture to uphold the integrity and accuracy of the regime and its contained data.

\section{Case and development context}
\input{tab-registered-expectations}
The system analyzed in this research was initially developed as part of a spring 2026 independent study around agentic engineering. Kabu is an iOS app in which users are guided toward gamified lessons, historical market scenarios, and simulated paper trading (Fig. 2), never putting real funds at stake, while the premium subscription adds practice features.

Kabu was the subject’s main project during this period, with other projects and the research record drawing on its resources and the lessons learned during its development. CaseLaw, a later project that turns this study’s lessons into a tool (Section VI), and Reprompt, a later project that improves dictated prompts, also ran under the regime.

The subject built Kabu part-time in spring 2026, secondary to coursework, then continued full-time from summer through a fall semester abroad. The app repository records 451 commits, 450 of them non-merge (Fig. 3). App commits fall on 62 of the 194 days between the first commit and the last. Speed partly mattered to him, mainly on long builds (Section V-B).

\input{fig-2b-commits}
The subject worked with Anthropic’s Claude throughout, and Claude was the primary builder of the app (426 of 451 commits carry a Claude trailer). Planning continued in claude.ai, which could not inspect the repository directly. The subject pasted build prompts into the builder and returned each slice’s output to the planner for audit. This resulted in a thorough but slow, copy-heavy iteration process, as the subject carried every handoff between agents. This did not last: by late June, planning, building, and any other necessary agentic roles had moved into their own environment within Claude Code’s desktop app.

Kabu 1.0, build 5, received another App Review rejection under Guideline 4.3(a) on September 30. At the October 16 freeze, version 1.1 was still on a development branch, with builds 6 and 7 archived locally. Neither reached TestFlight.

\section{Findings}
\input{fig-3-decisions}
\subsection{RQ1 observed conversion and later constraint}
A ledger entry’s identification date differed from the date of the source session it cited. This study tested a new date/session check on a separate test copy, deliberately giving an entry the wrong date, and the check correctly reported FAIL. The tested check was then installed in the integrity script. The following day, the implemented check caught another date/session mismatch before commit. The reference was corrected, the check passed, and the record was committed.

In the first case, the date was wrong and the cited session was correct. In the later case, the identification date was correct, but the session reference was wrong. Both of these failures produced a date or session disagreement, even though the correction type differed. This shows how a check developed from one failure can constrain later work when the same failure class recurs.

By comparison, during the development process, the subject encountered a freshly downloaded Firebase configuration file that still contained an old key. A check was initiated, which stopped the swap, and a corrected file passed later that same day. The standing rule was ratified the following day, though later catches remain unknown.

A content-pipeline agent caught a contradiction in Kabu’s paper-trading threshold while correcting a marketing claim. The threshold was typed in seven places, and only one was right. On August 3, the same day it fixed those errors, the fixing agent hard-coded the threshold in a new place. The recurrence was found four days later by pure chance.

This paper shares the original study’s view on the “failure as discovery” [1, Sec. VII-A] loop, but from a novice perspective. The original Subject mostly converted failures into the environment through lints, types, and models, including 577 project-specific analyses [1, Sec. V-C], whereas this study’s subject converted failures into the logging regime, instructions, the register, gates, and more. Of 78 ledger rows with a rule or gate recorded as the remedy, 54 included a gate. Of those gate-bearing rows, 24 concerned Reprompt and 14 concerned the research record. The Kabu app repository had three gate-bearing rows and ten rule-only rows. Not everything in the regime came from failure. The logging regime came from the study itself, and the register was created on August 2 in anticipation of App Review rather than in response to a failure or rejection.

Most of the rules came from failures found during development. Under the strictest test (a source published before the project began that states the rule itself, not a broader principle), 8 of the 68 eligible ledger rows through row DEF-426 had a published source, five of which the subject was unaware of. Under the agent’s broader reading, which also accepted general principles, the agent classified 50 of 68 as importable.

Another notable instance occurred when the regime’s integrity gate’s own parser was wrong during a test, reporting PASS over 98 rows when 99 existed. The filter skipped the altered row due to an extra space in its first cell. After the parser was widened, the same test included all 99 rows.

The integrity check returned FAIL for a duplicate session ID, but the command still committed and pushed. The references were corrected, and the correcting commit required a passing check.

The logged data show failures being converted into controls that later constrained agent work, aligning with the replicated study’s five-step loop [1, Fig. 4a]. The record shows when 65 of the 75 rules identified by the freeze became binding. For these rules, the median delay from the first recorded failure was zero days and zero sessions, meeting expectation P4h. In the subject’s experience, this process helped him establish governance for later systems. In CaseLaw, a CLAUDE.md appeared within one day of the first commit, compared with about eight weeks for Kabu. Ex post governance was still needed, though. In another project called Reprompt, the subject’s public privacy claim was found wrong the day after it was published. Structural failures continued. The guard constructed after the ninth two-writer collision blocked log and ledger writes on the tenth, but an edit to the session index leaked through, which the integrity gate caught before commit. P4e, P4f, and P4i did not meet their registered expectations, while P4g was partial (Table II).

\subsection{RQ2 judgment, authorization, and changes in delegation}
A spending limit interrupted the pre-submission audit after 45 of 71 agents had finished. The agent proposed summarizing the available results, although 24 planned verification checks had yet to run. The subject required the agent to finish the remaining planned verification rather than report the incomplete audit as finished. The completed audit as a whole refuted 16 findings.

Firebase reads were soon delegated, allowing the subject to spend less time within Firebase finding information that the agent needed. Firebase writes, deletions, and deployments still required explicit approval from the subject for each action. As of September 23, correspondence drafting returned to the human, which marked a reversal of delegation.

The agent proposed P1–P8, and the subject ratified them (Fig. 4). From September 9 onward, recorded exceptions allowed logs to be written before being shown. This often happened during smaller tasks or long-horizon tasks where the subject was less present. Standing authorization allowed reversible work subject to human veto, while irreversible, external, or legal steps still needed input. On long builds, the subject wanted the agent to keep going on an approved plan without waiting for him to approve every reversible step.

In the subject’s account, the agent has suggested many of the governance rules that are established within the subject’s regime. At the conclusion of this study, the subject can confidently say he would not have proposed or even noticed many of the changes now in the regime.

Agents also drafted rows about their own failures. Of 700 verification lines, 51 named a human or human-plus-agent actor, and no human reading of application code was recorded. The subject changed the agent-drafted record in at least 30 of 156 v2 sessions (P4b), but that is a floor on recorded intervention, not a measure of independent judgment.

Four device passes by the subject cleared iPad, and then the agent’s systematic drive found the tab bar doubled on every screen, a major UI/UX issue (DEF-175, DEF-177). This was a coverage failure.

\subsection{RQ2 what the developer could establish under external acceptance}
\input{fig-4-reach}
The subject’s second submission was rejected on August 16, with reasoning citing resemblance to other apps from a terminated developer. The subject trusted the agent’s memory that commit signing was enabled and, before checking the app repository, told App Review he could provide six months of signed Git history. This App Review troubleshooting often felt like something the agent would handle more competently than the non-expert subject. On August 16, an agent-run check found that 345 of 347 app commits were unsigned, and nine minutes later the necessary correction was made (Fig. 5, case 1).

The failure led to P3, the regime’s assertion-discipline rule, ratified on August 18. P3 requires claims to be re-derived from primary evidence when made. Its catches concern research-record claims, while its operation on a Kabu declaration to Apple remains unestablished. The rule’s existence alone does not establish a closed semantic gap.

MAGE defines the semantic gap as “the distance between where an engineering obligation arises and where the environment has sufficient meaning, evidence, and authority to determine whether it is satisfied” [8, Sec. 5.2].

When the developer did not write the code, statements or claims about it are carried rather than known to be true. These must be re-derived from the product each time they leave the project.

Publicly stated requirements must be distinguished from information held only by the platform. Published guidance that the subject did not know would indicate a knowledge gap, while case-specific meaning (unavailable inside the project) is interpreted through MAGE’s semantic gap [8, Sec. 5.2].

The August 13 rejection over the age-rating answer and missing Terms link (2.3.6 and 3.1.2) led to standing human checklist items (Fig. 5, case 2). A separate August 2 registration predicted that App Review would detect no declaration drift, and stated that review catching something the internal checks missed would reverse the prediction. The register had marked the age-rating answer as accurate, and the checklist had no item for the Terms link. By that criterion, the August 13 rejection reversed the prediction. Whether the new checklist items later caught a recurrence is unknown.

DEF-221, the age-rating/account-type restriction, shows that checking the app’s content missed what the developer was able to declare. Guideline 5.1.1(ix) [9], published before the August 13 rejection, asks that gambling apps come from a legal entity rather than an individual. Its application to simulated gambling through the age-rating answer is not stated in Apple’s guidelines, so whether only the platform held that meaning stays unknown. In 4.3(a), the matched apps were unnamed (Fig. 5, case 3), so the comparison could not be reconstructed internally. App Review retained authority over acceptance, while the subject could still govern his own evidence and responses.

On September 2, App Review maintained the 4.3(a) ruling, though its reply no longer mentioned the terminated account, and the matched apps remained unnamed. The six code repairs (Fig. 5, case 4) were included in the September 17 resubmission.

Failures exposed while responding to the rulings produced additional controls. Missing asset-generation records led to a retention rule (case 5), while the ledger’s inability to classify an external gatekeeper led to an enforced gatekeeper vocabulary (case 6). These controls govern the developer’s evidence and research record rather than resolve the platform’s rulings. The rulings therefore reached checklists or local patches, while failures arising in their handling led to standing rules and an internal machine gate (Fig. 5). No ruling itself produced a machine gate.

This study predicted that compliance failures would skew toward platform knowledge (P4c). Both coders assessed the same 30 compliance rows. The subject placed 18 on the project side, and the agent placed 17. Therefore, the prediction fails for each of them separately. This limits any broad claim that compliance failures depend on knowledge outside the project. The three external-acceptance cases (Fig. 5, cases 1 to 3) remain a narrower, case-specific reading.

The semantic-gap reading is exploratory: it uses the same evidence as those three cases and does not independently confirm their findings. Three selected cases cannot establish a causal gradient.

\section{Discussion}
For RQ1, this case traces failure-driven changes that constrained later work, consistent with the process proposed in the original study [1, Fig. 4a]. The later date/session catch demonstrates an installed check operating, while rapid rule binding alone does not demonstrate later constraint. Compounding (step 5) was not established in this record (Table II). For RQ2, agents proposed classifications and rules, and the subject ratified them, but the record cannot always separate independent judgment from accepting a recommendation. Controls could govern the developer’s declarations and research record, while the undisclosed comparison and acceptance decision remained outside his authority.

A check’s PASS can be trusted only after it has examined every input in its scope, since a skipped input can hide a failure. The check needs to actually block the commit or push until the failure is resolved. If the agent can just continue anyway, the check is reporting a failure without actually governing the work.

Similarly to the retrospective study of a non-expert operator by Ferris and Bonilla [7], this examination found that delegated checks may silently fail and shift oversight toward judging what a check actually observed. This study adds a contemporaneous defect ledger, pre-registered tests (Table II), and an outside platform gatekeeper which holds acceptance authority.

In the subject’s case, much of the technical judgment came from the agents, while the human approved work and challenged conclusions. The subject could tell from the plan that the audit was incomplete, but still relied on the agents to verify the individual findings. In the original case, the expert interpreted failures and changed the environment, and Claude later began suggesting plausible interventions [1]. The same failure-to-control loop was visible in both cases. What this case adds is a reason to distinguish who proposed a control from who judged it worth adopting. This suggests one change to the loop. Step 2, which the original assigns to the human [1, Sec. VI-B], can be split, with agents classifying failures and the developer ratifying the classifications. The two cases cannot establish how much of the difference between them was due to experience.

MAGE locates the engineer’s remaining skill in specification, identifying the properties that matter and deciding what evidence is appropriate [11, Sec. 7.4.1]. The agents wrote the gates in tools the subject did not know, so his part was mostly ratifying them. He could state what a check had to cover and which work needed his approval, but he could not read whether the code met that specification. The integrity parser that reported PASS over 98 of 99 rows did not cover every row it was meant to check, and only a deliberate test exposed it. Accepting an agent’s recommended default can become a risk when authorization to proceed is mistaken for evidence that the subject independently verified the work [3].

The original paper describes a system that answered to accessibility law and reports no outside gatekeeper holding acceptance authority over it. Neither study alone shows that an external gatekeeper is a context variable. In this case, a ruling that named its basis gave the developer something actionable to turn into a rule, but when a ruling left the matched apps unnamed, the comparison could not be reconstructed internally.

The subject translated lessons from Kabu’s development and the research record into CaseLaw, an npm package for maintaining project-specific governance mechanisms. First, rules keep references to the failures or reasoning behind them, so someone can understand why a rule exists before changing or removing it. Second, automatic checks start by warning when a rule is broken and can later be set to block work. The rule still applies even when part of it cannot be checked automatically. This case does not establish improved development outcomes for other users.

Two problems remain open: re-deriving developers’ declarations [12] about agent-built code before those declarations leave the project, and recording what was actually verified rather than only what was approved [3].

\section{Threats to validity}
Retrospectively evaluating one’s own work can offer deep, direct access to rationales that external methods may miss, but, in turn, this increases the risks of subjective overinterpretation as well as confirmation bias [1, Sec. VIII-B]. Due to this study lacking an independent team of reviewers, its counts are tied directly to verifiable repository data and notes recorded throughout the development process. Most were contemporaneous (490 of the 628 frozen rows were written in the same turn), which bounds the threat without removing it.

The subject’s logging regime exists only because of this study. In his October 12 notes, the subject wrote that the process “resulted in a regime that quite literally tests the theories it was set up to record.” Under the case-study definition used by Wohlin and Rainer, that places the study nearer action research [13]. The regime’s gates create some of the catches that the study counts. Changing logging intensity also limits comparisons over time.

Session logging ended on October 22, and the ledger and register on October 30, both before the planned end. No frozen number changes as a result.

The models, tools, task mix, and governance procedures changed together during the case. Nine Claude model versions appear in app commit trailers, and context compaction and changing task mix were registered confounds. Neither time spent on comparable tasks nor the ratio of governance to product code was measured. The record cannot isolate the effect of stronger governance from those changes, so comparisons over time do not establish a causal gain in velocity or reliability.

This study relies on an n = 1 design with a single subject who assumes both roles as the sole human developer and evaluator within a specific agentic development environment. This creates a risk that the resulting observations are artifacts of the subject’s development style and the chosen software ecosystem (Apple App Review as the platform’s gatekeeper; Anthropic’s Claude as the primary builder), rather than generalizable patterns [1, Sec. VIII-B]. The study’s findings identify the “human-agent capability fit” [1, Sec. VIII-C] from the perspective of a senior undergraduate who had used AI coding agents before 2026: his inexperience was with Swift and iOS, not with agents. This case study aims at theoretical rather than statistical generalization [10], [14], [15], though the limits above stand regardless.

\section{Ethics and availability}
The subject submitted Kabu so people could use it and would have done so regardless of the study. The study documented what happened during review and how he responded. At the time, he did not separately assess whether documenting the review for research was consistent with Apple’s terms.

The subject funded the work himself and formed TISL LLC, taking ownership of the app as his product; no salary or grant funded this study, and none was sought. The study’s protocol is archived under DOI 10.5281/zenodo.21987310. CaseLaw is available on npm. After completing the redaction pass, the author plans to release the frozen analyses, scripts, and count-level results along with the redacted dataset. Agent transcripts will remain private.

\section{Conclusion}
A developer without prior experience in the system’s main language was able to establish governance that caught recurring failures and constrained later agent work. Agents proposed rules, and the developer ratified them and required unfinished verification to be completed. He could check the evidence he submitted to App Review, though the acceptance decision remained with the platform. In the subject’s experience, building enforceable governance mechanisms alongside the work helped him learn when to let the agents continue and when to step in.

\section*{Acknowledgment and AI use disclosure}
The author consulted the original study’s authors for clarification on its method. James C. Davis suggested framing the study as a conceptual replication. His feedback helped the author distinguish what the case confirmed from what it added about judgment.

In all sections, Claude Code, OpenAI Codex and ChatGPT, and Google Gemini assisted with evidence assembly, source checking, suggesting revised wording for the author’s drafts, manuscript organization, proofreading, syntax refinement, and standardizing formatting. The author dictated, drafted, edited, and revised the manuscript. The author chose what Figs. 1–5 and Tables I–II would show and approved the versions the agents produced. Fig. 2 is a screenshot of the app, cropped by an agent. An agent produced Fig. 3 from the repository’s commit history. Claude Code also drafted research records and produced the sealed P4a/P4c codings; agents assisted with computation. Section III-C describes these contributions.

\end{document}

%% file: figstyle.tex
\definecolor{agent}{RGB}{46,110,190}     %
\definecolor{subject}{RGB}{236,150,60}   %
\definecolor{platform}{RGB}{60,60,60}    %
\definecolor{record}{RGB}{150,150,150}   %

\tikzset{
  theory/.style={draw=black,thick,rounded corners=3pt,fill=white,align=center,text width=2.3cm,font=\scriptsize\bfseries,inner sep=3pt,minimum height=0.8cm},
  anno/.style={draw=#1,line width=0.8pt,rounded corners=2pt,fill=#1!7,align=left,text width=3.9cm,font=\scriptsize,inner sep=3pt},
  chip/.style={draw=#1,line width=0.6pt,rounded corners=2pt,fill=#1!12,align=center,text width=2.45cm,font=\scriptsize,inner sep=2.5pt},
  box/.style={draw=black,rounded corners=2pt,fill=white,align=center,text width=2.35cm,font=\scriptsize,inner sep=3pt},
  flow/.style={->,>=stealth,thick},
}

%% file: fig-1-loop.tex
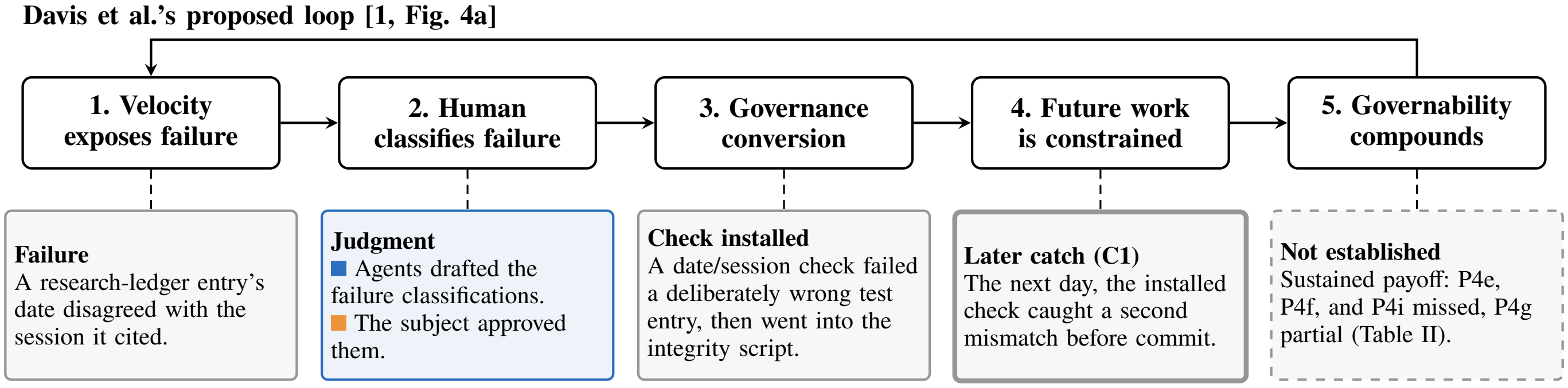
\begin{figure*}[!t]
\centering
\begin{tikzpicture}[x=1cm,y=1cm,
  lstep/.style={draw=black,thick,rounded corners=3pt,fill=white,align=center,text width=2.75cm,font=\small\bfseries,inner sep=3pt,minimum height=1.05cm},
  obs/.style={draw=#1,line width=0.8pt,rounded corners=2pt,fill=#1!8,align=left,text width=3.15cm,font=\footnotesize,inner sep=3pt,anchor=north,minimum height=1.95cm},
  link/.style={densely dashed,line width=0.6pt}]
\foreach \i/\x/\t in {1/1.75/{1. Velocity exposes failure},2/5.4/{2. Human classifies failure},3/9.05/{3. Governance conversion},4/12.7/{4. Future work is constrained},5/16.35/{5. Governability compounds}}
  \node[lstep] (s\i) at (\x,0) {\t};
\foreach \a/\b in {1/2,2/3,3/4,4/5} \draw[flow] (s\a) -- (s\b);
\draw[flow] (s5.north) -- ++(0,0.42) -| (s1.north);
\node[anchor=south west,font=\small\bfseries] at (0.15,0.95) {Davis et al.'s proposed loop [1, Fig.~4a]};
\node[obs=record] (o1) at (1.75,-1.0) {\textbf{Failure}\\A research-ledger entry's date disagreed with the session it cited.};
\node[obs=agent] (o2) at (5.4,-1.0) {\textbf{Judgment}\\\tikz[baseline=0pt]\fill[agent,sharp corners] (0,0) rectangle (5pt,5pt);\ Agents drafted the failure classifications. \tikz[baseline=0pt]\fill[subject,sharp corners] (0,0) rectangle (5pt,5pt);\ The subject approved them.};
\node[obs=record] (o3) at (9.05,-1.0) {\textbf{Check installed}\\A date/session check failed a deliberately wrong test entry, then went into the integrity script.};
\node[obs=record,line width=1.6pt] (o4) at (12.7,-1.0) {\textbf{Later catch (C1)}\\The next day, the installed check caught a second mismatch before commit.};
\node[obs=record,dashed] (o5) at (16.35,-1.0) {\textbf{Not established}\\Sustained payoff: P4e, P4f, and P4i missed, P4g partial (Table II).};
\foreach \i in {1,...,5} \draw[link] (s\i.south) -- (o\i.north);
\end{tikzpicture}
\caption{Governance conversion in Davis et al. [1, Fig.~4a] (top), with what this case's record shows at each step (bottom). Steps 1, 3, and 4 trace one research-record failure. A conversion counts once the installed control catches a later instance of the same failure class (C1). Installing the check at step 3 does not count on its own.}\label{fig:loop}
\end{figure*}

%% file: tab-a04-study-comparison.tex
\begin{table}[t]
\caption{Study design compared}\label{tab:study}
\centering\footnotesize
\renewcommand{\arraystretch}{1.15}
\begin{tabularx}{\columnwidth}{@{}>{\raggedright\arraybackslash}p{1.3cm}>{\raggedright\arraybackslash}X>{\raggedright\arraybackslash}X@{}}
\hline
 & \textbf{Original study [1]} & \textbf{This study} \\ \hline
\textbf{Case} & One expert, 16 years' professional experience; 12-week case; document accessibility remediation system & One senior CS undergraduate, no prior Swift; 30-week case, 14-week record \\ \noalign{\vskip 2pt{\color{black!22}\hrule height 0.4pt}\vskip 2pt}
\textbf{Record} & 88 contemporaneous field notes; repository history & 171 indexed sessions; 628 ledger rows, 490 logged in the same turn, 17 retrospective \\ \noalign{\vskip 2pt{\color{black!22}\hrule height 0.4pt}\vskip 2pt}
\textbf{Analysis} & The Subject and a critical author team; LLM instruments; a second author recoded 10 incidents & One human interpreter with agent instruments; two measures coded blind against sealed agent codes \\ \noalign{\vskip 2pt{\color{black!22}\hrule height 0.4pt}\vskip 2pt}
\textbf{Decision authority} & The Subject classified failures and changed architecture and controls; Claude later began suggesting interventions & Agents drafted rules and rows; the subject ratified them and granted permissions; App Review decided acceptance \\ \hline
\end{tabularx}
\end{table}

%% file: fig-2-kabu.tex
\begin{figure}[!t]
\centering
\includegraphics[width=0.5\columnwidth]{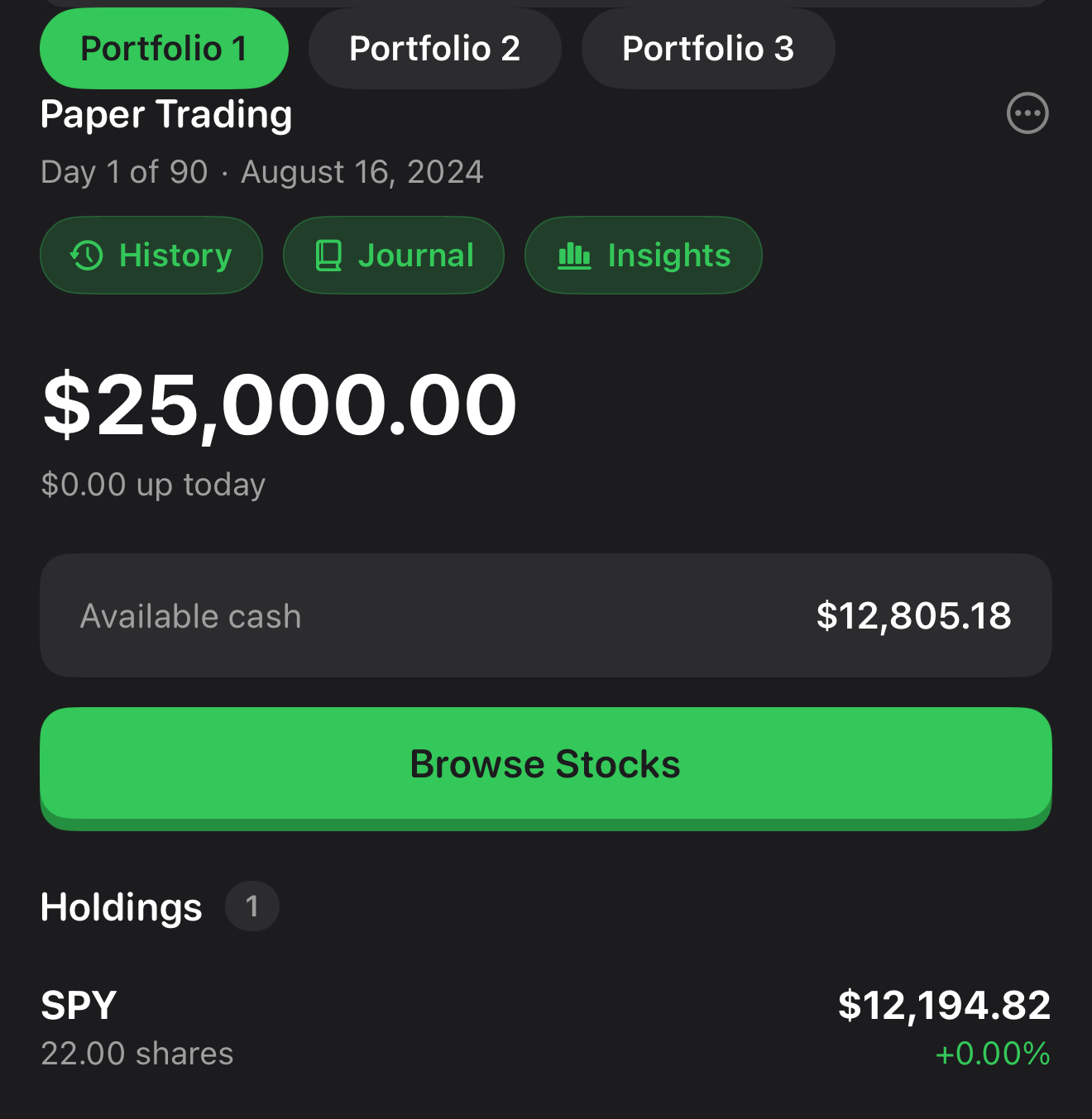}
\caption{A Kabu paper-trading session on day 1 of 90, using market data from August 16, 2024. The learner holds 22 shares of SPY and the rest in cash. No real funds are involved.}\label{fig:kabu}
\end{figure}

%% file: tab-registered-expectations.tex
\begin{table}[t]
\caption{Registered expectations and outcomes}\label{tab:reg}
\centering\footnotesize
\renewcommand{\arraystretch}{1.15}
\begin{tabularx}{\columnwidth}{@{}>{\raggedright\arraybackslash}p{0.62cm}>{\raggedright\arraybackslash}X>{\raggedright\arraybackslash}p{3.15cm}@{}}
\hline
 & \textbf{Measure: expected result} & \textbf{At the freeze} \\ \hline
\textbf{P4a} & Rule source: most rules could not have been imported at the start & \textbf{Depends on the source criterion:} subject 53 of 68 local after source lookup; agent 50 of 68 importable \\ \noalign{\vskip 2pt{\color{black!22}\hrule height 0.4pt}\vskip 2pt}
\multicolumn{2}{@{}>{\raggedright\arraybackslash}p{\dimexpr\columnwidth-3.15cm-2\tabcolsep\relax}}{\textbf{P4c (compliance)}\newline Knowledge locus: compliance failures mostly need platform knowledge} & \textbf{Not met} by either coder: 18 and 17 of 30 on the project side \\ \noalign{\vskip 2pt{\color{black!22}\hrule height 0.4pt}\vskip 2pt}
\textbf{P4e} & Rework churn: lower after the 08-02 v2 cutover & \textbf{Not met:} 0.547 after, 0.518 before; pooled 0.513 vs. 0.520 \\ \noalign{\vskip 2pt{\color{black!22}\hrule height 0.4pt}\vskip 2pt}
\textbf{P4f}$^{*}$ & Representation upkeep: share falls over time & \textbf{Not met:} 0.102 after, 0.028 before \\ \noalign{\vskip 2pt{\color{black!22}\hrule height 0.4pt}\vskip 2pt}
\textbf{P4g} & Reconstruction cost: fewer reads per write, more reads of representations & \textbf{Partial:} In nested runs, the share of reads targeting representations rose, and late Swift reads per write fell. Top-level data were sparse. \\ \noalign{\vskip 2pt{\color{black!22}\hrule height 0.4pt}\vskip 2pt}
\textbf{P4h} & Conversion lag: median of at most one session & \textbf{Met:} median zero (65 of 75 rules dated) \\ \noalign{\vskip 2pt{\color{black!22}\hrule height 0.4pt}\vskip 2pt}
\textbf{P4i} & Escaped defects: lower share shipped after the 08-02 cutover & \textbf{Not met:} 0.528 after, 0.211 before (all projects) \\ \hline
\end{tabularx}

\vspace{3pt}\raggedright\scriptsize Registered in 2026: P4a and P4c on 08-18, before coding; P4e and P4g to P4i on 09-30, first committed 10-08 with no computation in between; P4f on 10-09. Counts the agent had seen before registering P4e, P4h, and P4i are disclosed with the registrations. P4b, a floor with no expected direction, is reported in Section V-B; P4d is a definition. $^{*}$An agent computed a version of P4f before it was registered; its values were never reported, and the subject set the expectation without seeing them.
\end{table}

%% file: fig-2b-commits.tex
\begin{figure}[!t]
\centering
\includegraphics[width=0.92\columnwidth]{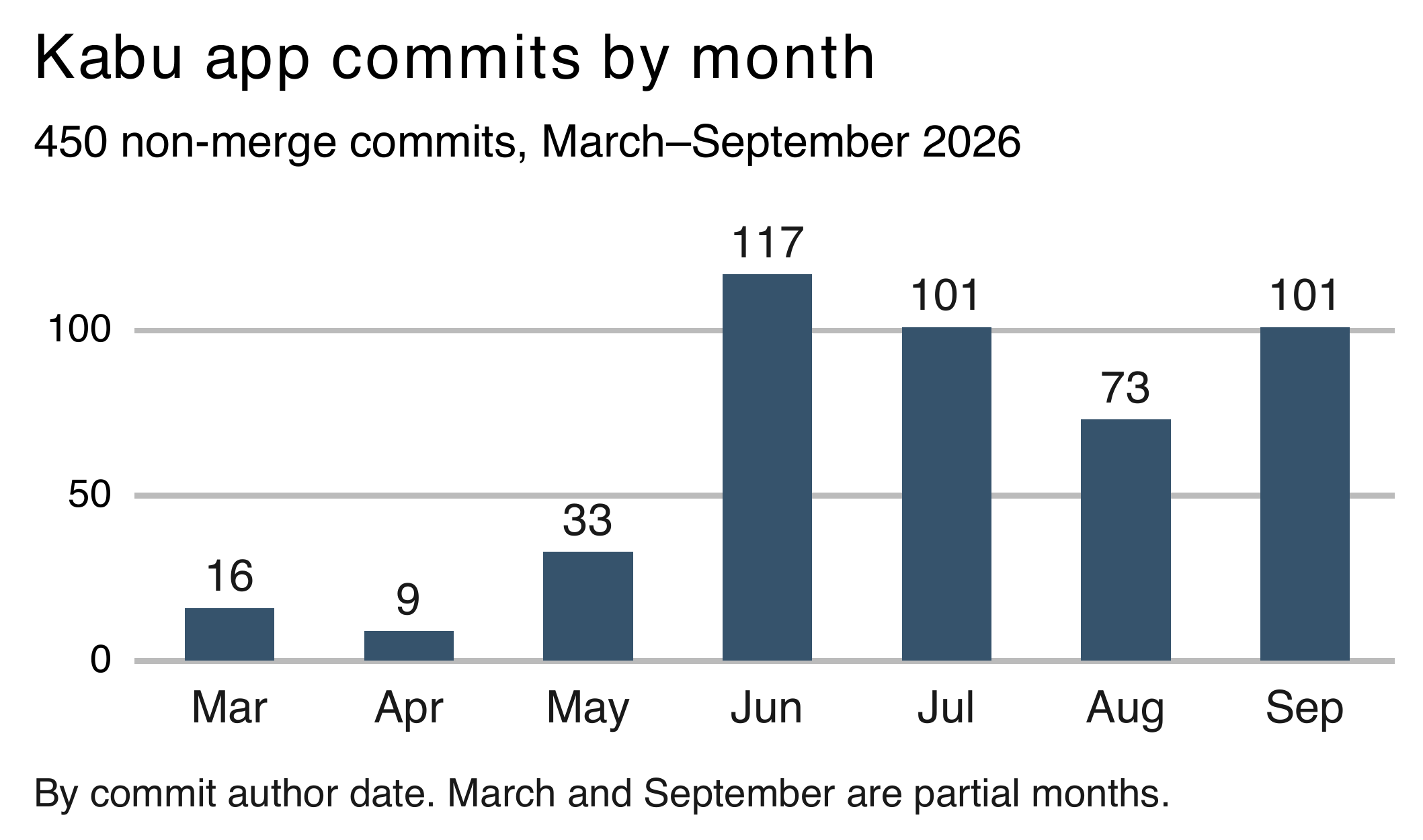}
\caption{Monthly commits to the Kabu app repository by author date. Commits show activity, not hours worked or productivity.}\label{fig:commits}
\end{figure}

%% file: fig-3-decisions.tex
\begin{figure*}[!t]
\centering
\begin{tikzpicture}[x=1cm,y=1cm]
\foreach \x/\h in {2.875/Build, 5.625/Detect, 8.375/Classify and draft, 11.125/Ratify and permit, 13.875/Finish the work, 16.625/Accept the app} {
  \node[font=\scriptsize\bfseries] at (\x,4.3) {\h};
}
\foreach \y/\who/\c in {3.2/Agent/agent, 1.6/Subject/subject, 0.0/App Review/platform} {
  \fill[\c!6] (0,\y-0.78) rectangle (18.0,\y+0.78);
  \draw[\c,line width=0.8pt] (0,\y-0.78) -- (0,\y+0.78);
  \node[font=\scriptsize\bfseries,text=\c!85!black,anchor=west,text width=1.3cm] at (0.1,\y) {\who};
}
\draw[gray!50] (0,3.99) -- (18.0,3.99);
\node[chip=agent] at (2.875,3.2) {426 of 451 app commits carry a Claude trailer};
\node[chip=agent] at (5.625,3.2) {Its systematic drive found the iPad tab bar doubled};
\node[chip=agent] at (8.375,3.2) {Drafted classifications, rules, and P1--P8};
\node[chip=agent] (fbr) at (11.125,3.2) {Delegated to it: Firebase reads and reversible work under standing authorization};
\node[chip=agent] at (13.875,3.2) {Proposed reporting the audit done at 45 of 71 agents};
\node[chip=subject] at (2.875,1.6) {No human reading of app code recorded};
\node[chip=subject] at (5.625,1.6) {Four device passes had cleared iPad};
\node[chip=subject] at (8.375,1.6) {Approved them; changed the drafted record in at least 30 of 156 sessions};
\node[chip=subject] (rat) at (11.125,1.6) {Ratified P1--P8; required approval for each Firebase write; took back correspondence 09-23};
\node[chip=subject] at (13.875,1.6) {Required the rest of the audit; the full audit refuted 16 findings};
\node[chip=subject] at (16.625,1.6) {Could correct claims, add checks, and respond};
\node[chip=platform,text=white,fill=platform] at (16.625,0.0) {Decided acceptance: 08-13, 08-16, 09-02, 09-30};
\end{tikzpicture}
\caption{Who held which decision in the case. Each lane shows what that actor did at each kind of decision. Delegation moved both ways: Firebase reads went to the agent, and correspondence came back to the subject. App Review alone decided acceptance; the subject could only correct, check, and respond.}\label{fig:decisions}
\end{figure*}
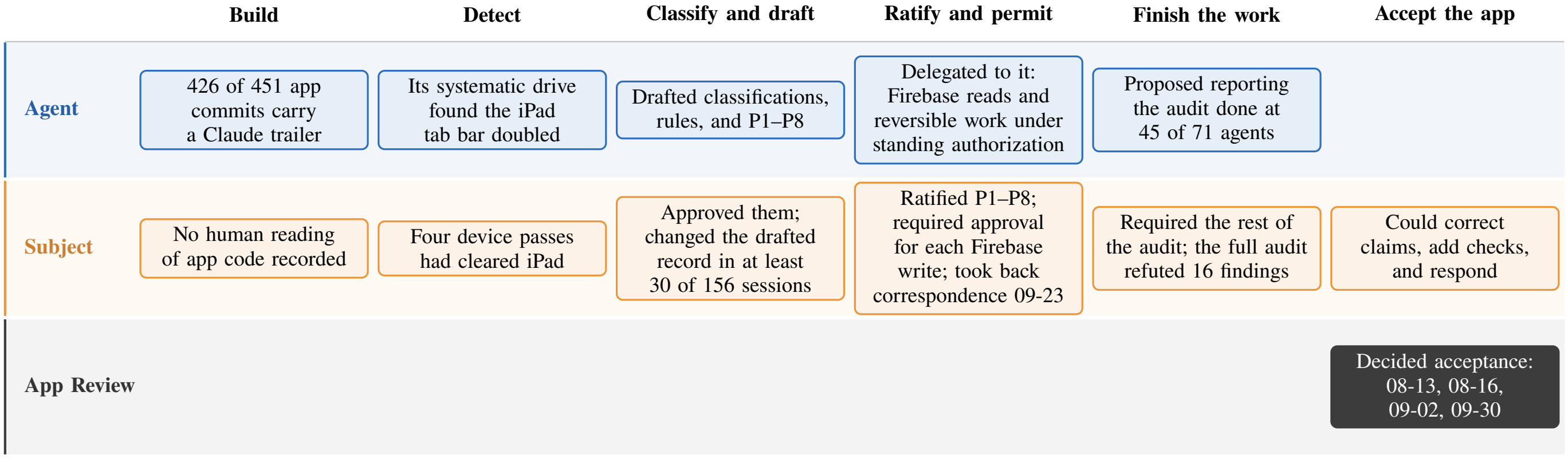

%% file: fig-4-reach.tex
\begin{figure}[!t]
\centering
\begin{tikzpicture}[x=1cm,y=1cm,
  case/.style={anchor=north west,align=left,text width=3.25cm,font=\scriptsize,inner sep=1pt},
  grp/.style={anchor=west,font=\scriptsize\bfseries\itshape,inner sep=1pt},
  lvl/.style={align=center,text width=1.08cm,font=\scriptsize\bfseries,anchor=south,inner sep=1pt}]
\foreach \x in {4.0,6.4} \fill[black!6] (\x-0.6,-7.0) rectangle (\x+0.6,0.05);
\node[lvl] at (4.0,0.1) {None};
\node[lvl] at (5.2,0.1) {Local patch};
\node[lvl] at (6.4,0.1) {Standing human control};
\node[lvl] at (7.6,0.1) {Machine gate};
\draw[flow,black!60] (3.4,0.98) -- node[above,font=\scriptsize\itshape]{reach inside the project} (8.2,0.98);
\newcommand{\row}[5]{%
  \node[case] at (0,#1) {\textbf{#2}\\\textit{#3}};
  \ifx#4n\node[font=\normalsize\bfseries,text=platform] at (4.0,#1-0.15) {$\times$};
  \else\draw[line width=3pt,#5!65,line cap=round] (3.5,#1-0.15) -- (#4,#1-0.15); \fill[#5] (#4,#1-0.15) circle (3.4pt);\fi}
\node[grp] at (0,-0.22) {The subject's declaration};
\row{-0.42}{1 Signing claim (the subject's)}{C1: P3 caught later research claims, not yet an app declaration}{6.4}{agent}
\draw[black!35] (0,-1.62) -- (8.2,-1.62);
\node[grp] at (0,-1.82) {App Review's rulings};
\row{-2.02}{2 Age rating, Terms link}{C1: no later firing recorded}{6.4}{agent}
\row{-2.72}{3 4.3(a) comparison}{Matched apps never named. App Review decided, so no control to test}{n}{platform}
\draw[black!35] (0,-3.85) -- (8.2,-3.85);
\node[grp] at (0,-4.05) {A response, and failures in handling the rulings};
\row{-4.25}{4 Six code repairs}{Patches in the 09-17 build. The 09-30 rejection is not a C1 test}{5.2}{agent}
\row{-5.17}{5 Icon origin lost}{Rule: keep generation records. C1: not yet seen to fire}{6.4}{agent}
\row{-6.09}{6 No ledger value for App Review}{Gate on the vocabulary. C1: test passed, no later firing}{7.6}{agent}
\end{tikzpicture}
\caption{How far governance reached in the external-acceptance cases, an exploratory reading on the reach scale of Section III-B. Each bar ends at the strongest control the case produced inside the project, which shows its reach, not that it works. C1 status is in italics. No ruling itself produced a machine gate.}\label{fig:reach}
\end{figure}
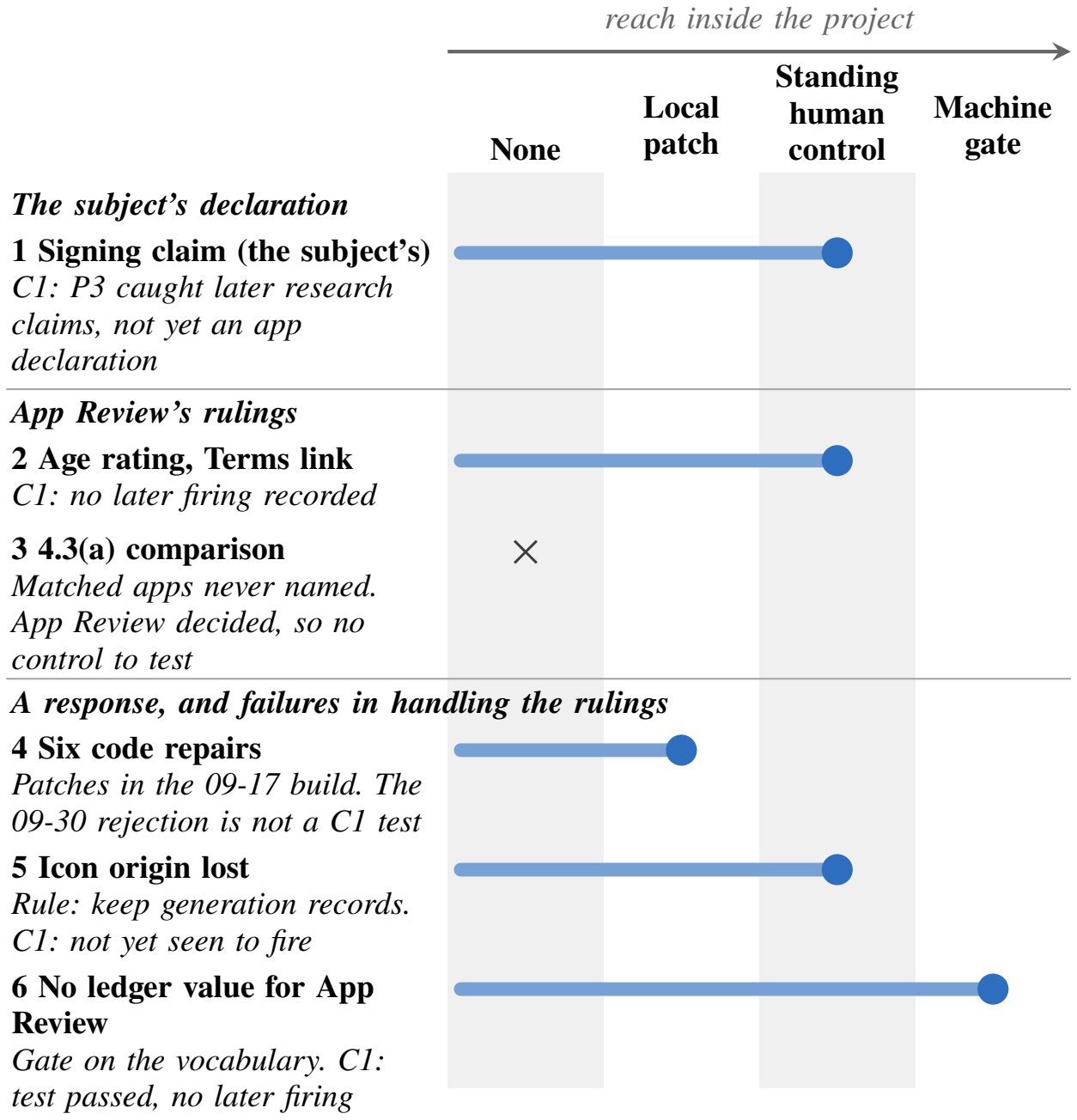